\documentclass[conference]{IEEEtran}
\IEEEoverridecommandlockouts
\usepackage{amsmath,amssymb,amsthm,graphicx,booktabs,cite,url,algorithm,algpseudocode,float}
\graphicspath{{figures/}}
\newtheorem{proposition}{Proposition}
\begin{document}

\title{AoI-Aware Harmful Inter-Edge Model Relaying in Vehicular Edge Learning}
\author{
\IEEEauthorblockN{Juntong Liu, Kangkang Sun, Jianhua Li, and Xiuzhen Chen}
\thanks{This work was supported in part by the National Natural Science Foundation of China under Grants 62501397 and 62572314. \textit{Corresponding author: Xiuzhen Chen}. Juntong Liu and Kangkang Sun contributed equally to this work (co-first authorship).}
\thanks{Juntong Liu, Kangkang Sun, Jianhua Li, and Xiuzhen Chen are with the Shanghai Key Laboratory of Integrated Administration Technologies for Information Security, the School of Computer Science, Shanghai Jiao Tong University (SJTU), Shanghai 200240, China (Email: \{ljttt0824, szpsunkk, lijh888, chenxz\}@sjtu.edu.cn).}
}
\maketitle

\begin{abstract}
Multi-edge vehicular learning enables edge servers to exchange models without
sharing raw vehicle data. However, a successfully delivered model can degrade
the receiver's learning performance. We study harmful inter-edge relaying
under non-IID data over a time-varying directed network, accounting for
contact feasibility, transmission latency, decoding reliability, and age of
information (AoI). Harmfulness is quantified by the receiver's cumulative risk
gap between paired trajectories that accept or reject the same delivered model
over a finite horizon. A smoothness-based analysis shows that equal-AoI relays
can have opposite effects, depending on source--target alignment, model
mismatch, and fusion weight. We further evaluate a receiver-side diagnostic
plug-in that accepts, attenuates, or rejects delivered models using model
sketches and probe estimates. On MNIST at non-IID level $\alpha=0.5$,
increasing AoI from 0 to 16 rounds changes the paired gain relative to relay-off
from $+3.71$ to $-2.74$ percentage points. Among 24 held-out BDD100K relay
events, 45.8\% are harmful over five rounds. Under measured vehicular Wi-Fi
trace replay, the plug-in improves FedStaleWeight final accuracy by
2.97--4.28 percentage points across Ring, Chain, and Star topologies.
\end{abstract}

\begin{IEEEkeywords}
Vehicular edge learning, multi-edge networks, model relay, age of information,
counterfactual harmfulness.
\end{IEEEkeywords}

\section{Introduction}
Vehicular federated learning places roadside or access-edge servers close to
moving vehicles, reducing raw-data transfer while supporting collaborative
perception. In a multi-ES deployment, vehicles migrate between coverage areas
and neighboring ESs exchange learned models over intermittent V2X or
inter-edge links~\cite{liang2017vehicular,boban2016v2x}. Contact duration
determines whether a model can be delivered, rate and queueing determine its
age on arrival, and packet loss determines which checkpoint is available.
Meanwhile, each ES observes a different vehicle population and scene
distribution. A model can therefore be successfully decoded yet harm the
receiving learner.

Freshness-aware scheduling and asynchronous aggregation reduce delay and stale
update effects~\cite{sun2017update,yates2021age,xie2019asynchronous}, while
overlap- and topology-aware methods exploit inter-edge
cooperation~\cite{ji2026fedoc,chen2024fedmeld,shi2025dystop}. They primarily
answer \emph{whether, when, or where to relay}. They do not directly answer the
receiver-side question considered here: \emph{when does an accepted inter-ES
relay actively harm the target learner?} Link failure, low utility, and a
harmful effect after successful delivery are distinct events.

This question is also distinct from single-ES vehicle selection. Single-ES
work chooses vehicle updates for one common aggregator. Here, each ES already
has its own model, data distribution, and optimization history; the object is
a directed model transfer from one ES to another. We study its target-side
effect rather than vehicle participation or radio-resource allocation.

\subsection{Contributions and Scope}
The contributions are fourfold.
\begin{itemize}
\item \emph{Phenomenon and definition:} We observe that a successfully
delivered inter-edge model can degrade the receiver's learning performance
compared with rejecting that model. To the best of our knowledge, we are the
first to introduce harmful inter-edge relaying to characterize this phenomenon
in vehicular edge learning and quantify its impact through the finite-horizon
cumulative risk gap between paired receiver trajectories that accept or reject
the same delivered model.
\item \emph{Vehicular network model:} We couple dynamic directed connectivity,
vehicle association, contact feasibility, rate-dependent latency, decoding
reliability, topology, and receiver-side AoI with inter-ES model delivery.
\item \emph{Harmfulness mechanism:} A finite-horizon formulation and
smoothness-based analysis connect AoI, source--target mismatch, alignment, and
fusion strength, and prove that equal-AoI relays can have opposite effects.
\item \emph{Heuristic protection case study:} We formulate a lightweight receiver-side
diagnostic after a native relay policy and examine accept--attenuate--reject
actions. Tests on the real-world BDD100K dataset and measured vehicular Wi-Fi
trace replay demonstrate conditional value and identify failure modes.
\end{itemize}

\subsection{Related Work}
Federated learning reduces raw-data exchange in decentralized
systems~\cite{mcmahan2017communication,kairouz2021advances}. Mobile-edge
studies address heterogeneous computation, bandwidth, and participation;
FedProx and SCAFFOLD
mitigate non-IID optimization drift~\cite{li2020fedprox,karimireddy2020scaffold}.
These methods do not isolate the effect of one accepted inter-ES model on a
specific receiver. AoI quantifies information freshness rather than task
compatibility~\cite{sun2017update,yates2021age}. FedAsync-style weighting
attenuates stale models~\cite{xie2019asynchronous}, and multi-edge approaches
exploit overlap, adaptive mixing, or topology control~\cite{ji2026fedoc,
chen2024fedmeld,shi2025dystop}. We complement these native policies with a
target-side counterfactual diagnostic rather than replacing their scheduling
objectives.

The distinction from ordinary stale-update mitigation is important. A stale
update can still be aligned with the target objective, while a fresh update
from a different vehicle population can be harmful after fusion. Conversely,
an old checkpoint can be useful when it supplies a missing class or scene
mode. Consequently, a link-level success probability and an AoI threshold are
not sufficient statistics for the receiver-side learning outcome. Our goal is
to expose this conditional gap and quantify it under controlled paired
trajectories, rather than to introduce another global aggregation rule.

The distinction also clarifies the communication contribution. Existing
topology-aware methods decide which edges or neighborhoods should cooperate;
asynchronous methods decide how much to attenuate an update that has already
arrived. We retain those policies as native candidates and place the proposed
diagnostic after delivery. This makes the mechanism compatible with different
routing and resource-control choices while keeping the paper's claim focused
on harmfulness, not on a new optimizer or a physical-layer security protocol.

\section{Vehicular Multi-Edge System Model}
Let $\mathcal E=\{1,\ldots,E\}$ denote ESs and
$\mathcal V=\{1,\ldots,V\}$ vehicles. We use two coupled time scales: $t$
indexes logical FL rounds, while $\delta_t$ seconds is the physical duration
of one local-training and relay-control interval. The
time-varying directed graph is $\mathcal G(t)=(\mathcal E,\mathcal L(t))$;
$(j,i)\in\mathcal L(t)$ means source ES $j$ may attempt a relay to target ES
$i$. Directionality captures asymmetric blockage, interference, queue state,
and contact duration. Vehicle $v$ has position $q_v(t)$ and velocity $u_v(t)$,
with $q_v(t+1)=q_v(t)+u_v(t)\delta_t$, where $\delta_t$ is the physical
duration of a control interval. If $\mathcal A_i$ is ES $i$'s coverage region,
$\mathcal V_i(t)=\{v:q_v(t)\in\mathcal A_i\}$ is its active vehicle set and
$O_{ij}(t)=\mathcal V_i(t)\cap\mathcal V_j(t)$ is the overlap. Mobility thus
changes both the relay graph and local data distributions. The association
indicator $a_{iv}(t)=\mathbf 1\{v\in\mathcal V_i(t)\}$ records attachment, and
$|\mathcal S|$ denotes set cardinality. A superscript denotes round, the
ordered subscript $ji$ denotes source $j$ to target $i$, a bar is a local-only
state, and hats denote receiver estimates.

The two time scales are kept explicit because a relay may be feasible at the
start of a round but arrive after the target has completed another local
update. Accordingly, $t$ tracks discrete optimization progress, while physical
arrival time is determined by the round duration $\delta_t$ together with
contact, queueing, and processing delays. The model does not assume symmetric
coverage or a common data objective:
$\mathcal V_i(t)$ affects local samples, while $\mathcal L(t)$ controls which
directed model transfers can be attempted. These distinctions are needed to
separate a missing packet from an older packet that is successfully decoded
and subsequently harms the target.

ES $i$ has target distribution $P_i^t$, model $w_i^t\in\mathbb R^d$, model
mapping $h_w$, and per-sample loss $\ell$. Its risk is
\begin{equation}
R_i^t(w)=\mathbb E_{(x,y)\sim P_i^t}[\ell(h_w(x),y)].
\label{eq:risk}
\end{equation}
Here $(x,y)$ is an input-label pair and the expectation is taken on the target
distribution, not the source distribution $P_j^{\tau_j}$ associated with
checkpoint $w_j^{\tau_j}$.
After local vehicle training and aggregation, the pre-relay state is
$\bar w_i^{t+1}=w_i^t-\eta g_i^t+\xi_i^t$, where $\eta$ is the step size,
$g_i^t$ the aggregate update direction, and $\xi_i^t$ optimization noise.
This abstraction permits any native local FL optimizer and separates local
training from the subsequent cross-ES perturbation.

\begin{figure}[t]
\centering
\includegraphics[width=\columnwidth]{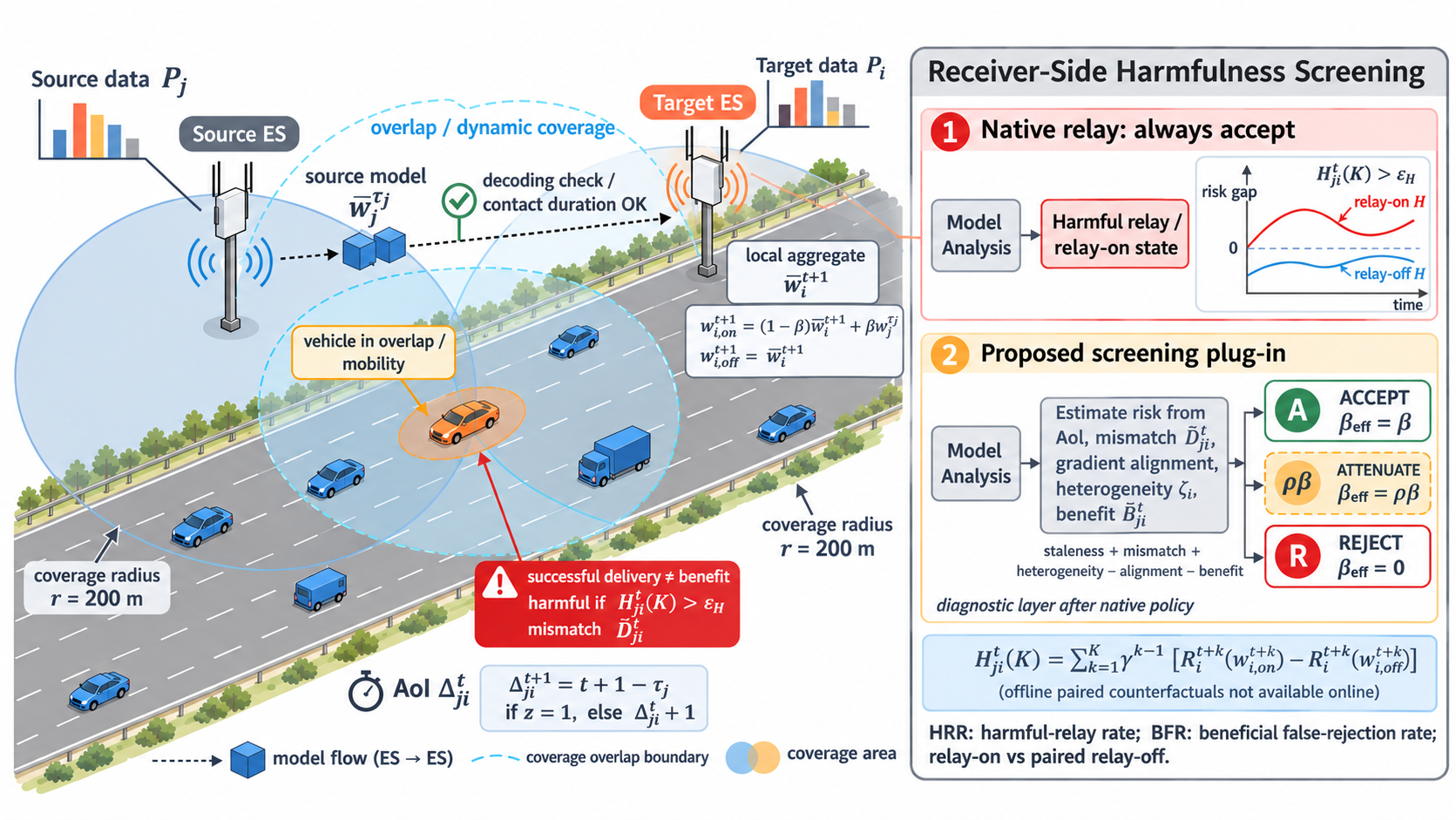}
\caption{Dynamic vehicular multi-ES relaying. Communication state determines
which checkpoint arrives; target compatibility determines whether fusion is
beneficial or harmful. Paired relay-on/off evaluation is offline.}
\label{fig:system}
\end{figure}

For edge $j\to i$, let $M_j$ be payload bits, $W_{ji}(t)$ bandwidth, $P_j$
transmit power, $h_{ji}(t)$ channel power gain, $I_{ji}(t)$ interference, and
$N_0$ noise spectral density. Rate and end-to-end relay latency are
\begin{equation}
\begin{aligned}
C_{ji}(t)&=W_{ji}(t)\log_2\!\left(1+\frac{P_jh_{ji}(t)}{N_0W_{ji}(t)+I_{ji}(t)}\right),\\
T_{ji}^{\rm rel}&=M_j/C_{ji}(t)+T_{ji}^{\rm queue}+T_{ji}^{\rm proc},
\end{aligned}
\label{eq:link}
\end{equation}
where $T_{ji}^{\rm queue}$ and $T_{ji}^{\rm proc}$ are queueing and processing
delays, so $T_{ji}^{\rm rel}$ is the time from transmission start to a usable
model. The contact indicator $c_{ji}^t$ equals one if contact remains open for
at least $T_{ji}^{\rm rel}$. Conditional on contact,
$r_{ji}^t\sim\mathrm{Bernoulli}(p_{ji}^{\rm rel}(t))$ is the decoding outcome,
and $z_{ji}^t=c_{ji}^tr_{ji}^t$ denotes successful delivery. Hence contact
interruption, decoding failure, and post-delivery harm are distinct events.

If the delivered checkpoint was produced at source round $\tau_j$, its
receiver-side AoI evolves as
\begin{equation}
\Delta_{ji}^{t+1}=\begin{cases}
t+1-\tau_j,&z_{ji}^t=1,\\
\Delta_{ji}^t+1,&z_{ji}^t=0.
\end{cases}
\label{eq:aoi}
\end{equation}
AoI is measured in FL rounds. Success resets it to elapsed checkpoint age;
loss prevents a reset, while low rate and queueing increase arrival age.
The communication tuple
$\chi_{ji}^t=(c_{ji}^t,p_{ji}^{\rm rel}(t),C_{ji}(t),T_{ji}^{\rm rel},
\Delta_{ji}^t)$ determines availability and arrival time, but not learning
compatibility.

Conditional on $z_{ji}^t=1$, the native relay policy supplies fusion weight
$\beta\in(0,1]$. Relay-on and paired relay-off states are
\begin{equation}
w_{i,\mathrm{on}}^{t+1}=(1-\beta)\bar w_i^{t+1}+\beta w_j^{\tau_j},\quad
w_{i,\mathrm{off}}^{t+1}=\bar w_i^{t+1}.
\label{eq:fuse}
\end{equation}
$\beta$ is the fraction of source parameters injected into the target:
$\beta=1$ replaces the local-only state and smaller values interpolate.
Paired future trajectories share initialization, client sampling, minibatch
order, and channel realizations; only the candidate relay differs. For horizon
$K\in\mathbb N_+$ and discount $\gamma\in(0,1]$, define
\begin{equation}
\mathcal H_{ji}^{t}(K)=\sum_{k=1}^{K}\gamma^{k-1}
\left[R_i^{t+k}(w_{i,\mathrm{on}}^{t+k})-
R_i^{t+k}(w_{i,\mathrm{off}}^{t+k})\right].
\label{eq:harm}
\end{equation}
A delivered relay is harmful when
$\mathcal H_{ji}^{t}(K)>\epsilon_H$, where $\epsilon_H\ge0$ is a practical
margin fixed before testing. Here $k$ indexes future rounds and $\gamma$
discounts later risk. HRR is the harmful fraction among accepted events; BFR
is the fraction of rejected events with $\mathcal H_{ji}^{t}(K)<-\epsilon_H$.
The relay-off trajectory is available only for offline paired evaluation, not
to the online receiver.

\noindent\textbf{Network-to-Learning Coupling.}
The distinction between delivery and harmfulness is essential. The network
state $\chi_{ji}^t$ filters the candidate stream: contact and decoding decide
whether the event exists at the receiver, while latency and failures determine
the timestamp of the next successful checkpoint. The learning state
$\psi_{ji}^t=(P_i^t,P_j^{\tau_j},w_i^t,w_j^{\tau_j},g_i^t,\beta)$ then
determines how that delivered checkpoint interacts with the target. Thus the
quantity of interest is the conditional event
\begin{equation}
\Pr\!\left(\mathcal H_{ji}^{t}(K)>\epsilon_H\mid
z_{ji}^t=1,\chi_{ji}^t,\psi_{ji}^t\right),
\label{eq:conditional}
\end{equation}
not the packet-error probability. A more reliable link can expose the target
to more beneficial \emph{and} more harmful checkpoints. Likewise, a failed
transfer cannot be an accepted harmful relay, although repeated failures may
increase the age of a later successful transfer. This selection effect is why
HRR must be interpreted jointly with attempt, success, and acceptance counts.

Topology enters in two ways. First, $\mathcal L(t)$ changes the number and
identity of source candidates. Second, mobility changes $P_i^t$ as vehicles
cross cells, so the same directed edge can experience time-varying model
compatibility even at constant channel quality. Ring, Chain, and Star graphs
therefore need not order policies identically. Our experiments treat topology
as a mechanism variable rather than assuming that a result on one graph
generalizes to another.

Equation~(\ref{eq:harm}) is deliberately target-specific. A source checkpoint
can be accurate on $P_j^{\tau_j}$ but harmful on $P_i^{t+k}$, and one relay may
help one target while harming another. This rules out source validation
accuracy as a sufficient screening signal. It also distinguishes harmfulness
from conventional convergence analysis, which typically averages performance
over all clients or servers and can hide receiver-level degradation.

\section{Harmfulness Mechanism and Diagnostic Interface}
Let $F_i$ denote (\ref{eq:risk}) with its round index suppressed,
$\nabla F_i$ its gradient, and $L$ the gradient Lipschitz constant. For fusion
displacement $d=\beta(w_j^{\tau_j}-\bar w_i^{t+1})$, the descent lemma gives
\begin{equation}
F_i(\bar w_i^{t+1}+d)-F_i(\bar w_i^{t+1})
\le\langle\nabla F_i(\bar w_i^{t+1}),d\rangle+\tfrac{L}{2}\|d\|^2.
\label{eq:smooth}
\end{equation}
The signed term measures alignment; the quadratic term penalizes a large
perturbation. This one-step bound motivates observable features but is not a
finite-horizon safety guarantee.

\begin{proposition}[AoI is not a sufficient relay statistic]
At a target state with $\nabla F_i\ne0$, fixed AoI $\Delta$ and fusion weight
$\beta>0$ admit two delivered source models with equal displacement norm but
opposite signs of the one-step target-risk change.
\end{proposition}
\begin{proof}
Choose $d_{\pm}=\pm\epsilon\nabla F_i/\|\nabla F_i\|$ for sufficiently small
$\epsilon>0$. Differentiability gives
$F_i(w+d_{\pm})-F_i(w)=\pm\epsilon\|\nabla F_i\|+o(\epsilon)$. The two source
models can carry the same timestamp and hence the same AoI.
\end{proof}

The construction fixes the communication state, including the timestamp and
therefore $\Delta$, while changing only the direction of the delivered-model
perturbation relative to the target gradient. It therefore rules out any
decision rule based on AoI alone, even before considering multi-step local
updates. In the full system, the wireless state controls which perturbations
are observed and the learning state controls their sign; the harmfulness
problem is precisely the interaction of these two conditional distributions.

Freshness still bounds the possible displacement. If source drift per round
is at most $c_{\Delta,j}$, then
$\|w_j^t-w_j^{\tau_j}\|\le c_{\Delta,j}\Delta_{ji}^t$. Let
$D_{ji}^{t}=\|w_j^{\tau_j}-w_i^t\|$ be source--target mismatch, $\zeta_i$
target heterogeneity, $g_i$ the target update scale, and $B_{ji}^t$ estimated
fresh-transfer benefit. A smoothness-motivated diagnostic is
\begin{align}
\widehat S_{ji}^{t}(\beta)={}&a_1\beta^2
\big[(\widehat c_{\Delta,j}\widehat\Delta_{ji}^{t})^2+
(\widehat D_{ji}^{t})^2\big]+a_2\eta^2(\widehat\zeta_i)^2\nonumber\\
&-a_3\beta\eta(\widehat g_i)^2-\widehat B_{ji}^{t}(\beta),
\label{eq:score}
\end{align}
where $a_1,a_2,a_3>0$ are calibration coefficients. The positive terms encode
age-amplified drift, mismatch, and heterogeneity; the negative terms encode
target alignment and expected fresh-transfer benefit. Thus a positive score
marks a nominal risk region, not a calibrated probability or exact crossing.

For interpretation, define
$\widehat Q=a_3\beta\eta(\widehat g_i)^2+\widehat B_{ji}^t(\beta)
-a_1\beta^2(\widehat D_{ji}^t)^2-a_2\eta^2(\widehat\zeta_i)^2$.
When $\widehat Q\ge0$, the zero-score contour is
\begin{equation}
\widehat\Delta_{ji}^{\star}=
\frac{1}{\widehat c_{\Delta,j}}
\sqrt{\frac{\widehat Q}{a_1\beta^2}}.
\label{eq:boundary}
\end{equation}
Mismatch, heterogeneity, or stronger fusion can shrink this nominal admissible
age region. Proposition~1 still prevents interpreting
$\widehat\Delta_{ji}^{\star}$ as a universally safe or exact harmfulness
crossing.

\subsection{Mechanistic Consequences}
Let $\bar D_{ji}^t=\|w_j^{\tau_j}-\bar w_i^{t+1}\|$ and let $\theta_{ji}^t$
be the angle between $\nabla F_i(\bar w_i^{t+1})$ and the delivered-model
direction. Equation~(\ref{eq:smooth}) becomes
\begin{equation}
\Delta F_i\le
\beta\|\nabla F_i\|\bar D_{ji}^t\cos\theta_{ji}^t
+\frac{L}{2}\beta^2(\bar D_{ji}^t)^2.
\label{eq:orientation}
\end{equation}
This separates three roles. AoI and mobility can enlarge the feasible
$\bar D_{ji}^t$ region; source--target compatibility controls the signed
$\cos\theta_{ji}^t$ term; and $\beta$ scales alignment linearly but the
smoothness penalty quadratically. When $\cos\theta_{ji}^t<0$, a sufficiently
small $\beta$ can make the upper bound negative, providing a one-step descent
certificate. When $\cos\theta_{ji}^t\ge0$, freshness alone cannot provide such
a certificate. Neither case proves the $K$-step counterfactual sign because
later local updates and data drift alter the trajectory.

Network reliability therefore acts as a selection mechanism rather than a
learning label. Contact, rate, and decoding determine which $(\Delta,
\bar D,\theta)$ triples reach the receiver; topology changes their source
mixture. This explains why HRR may change with link success even when the
receiver rule is fixed, and why a threshold calibrated on one topology need
not transfer to another.

For low-overhead estimation, source and target use the same random projection
$s(w)=Pw$, with $P\in\mathbb R^{m\times d}$ and $m\ll d$:
\begin{equation}
\widehat D_{ji}^{t}=\|s(w_j^{\tau_j})-s(w_i^t)\|_2,\quad
\widehat g_i=\|s(w_i^t)-s(w_i^{t-1})\|_2/\eta.
\label{eq:sketch}
\end{equation}
A public probe estimates trial gains $\widehat G(\beta)$ and
$\widehat G(\rho\beta)$, where $\rho\in(0,1)$ is an attenuation factor.
The native policy still chooses edges, resources, routes, and base $\beta$.
The plug-in operates after delivery and cannot recover transmission cost. We
use it only to test whether harmfulness information can conditionally improve
a native policy; it is not the main algorithmic claim.

\begin{algorithm}[H]
\caption{Receiver-side harmfulness diagnostic plug-in}
\label{alg:gate}
\begin{algorithmic}[1]
\Require Delivered candidate $(j\!\to\!i,w_j^{\tau_j},\beta)$; attenuation $\rho$; frozen thresholds $\tau_A,\tau_T$
\State Compute timestamp, link, sketch, and probe features
\State Evaluate $(\widehat G(\beta),\widehat S(\beta))$ and $(\widehat G(\rho\beta),\widehat S(\rho\beta))$
\If{$\widehat G(\beta)>0$ and $\widehat S(\beta)\le\tau_A$}
  \State \textbf{Accept}: $\beta_{\rm eff}\gets\beta$
\ElsIf{$\widehat G(\rho\beta)>0$ and $\widehat S(\rho\beta)\le\tau_T$}
  \State \textbf{Attenuate}: $\beta_{\rm eff}\gets\rho\beta$
\Else
  \State \textbf{Reject}: $\beta_{\rm eff}\gets0$
\EndIf
\State Fuse by (\ref{eq:fuse}); update only revealed history
\State Log paired rollout offline, never for the current decision
\end{algorithmic}
\end{algorithm}

The online and offline roles are intentionally separated. Paired rollouts
produce labels for scientific measurement and held-out evaluation, whereas an
online target can only use timestamps, link metadata, sketches, its current
probe, and previously revealed outcomes. Any coefficient fitted from the
current event's future off trajectory would leak the answer. Consequently,
Algorithm~\ref{alg:gate} is evaluated as an empirical diagnostic interface;
we do not infer $\mathcal H$ from (\ref{eq:score}) with a formal coverage
guarantee.

\subsection{Receiver-side plug-in operation}
The native relay policy remains responsible for candidate edges, route and
resource choices, and the base fusion weight. The plug-in is invoked only
after a checkpoint has arrived, so it cannot recover transmission cost or
replace link scheduling. Its purpose is narrower: expose whether a
harmfulness signal can be operationalized as a conservative post-delivery
protection layer. A positive full-weight probe gain with a low nominal score is
accepted; an uncertain full-weight decision is retried with attenuated weight;
otherwise the candidate is rejected. This interface is therefore a mechanism
case study rather than a complete relay scheduler.

\begin{figure*}[!t]
\centering
\includegraphics[width=\textwidth]{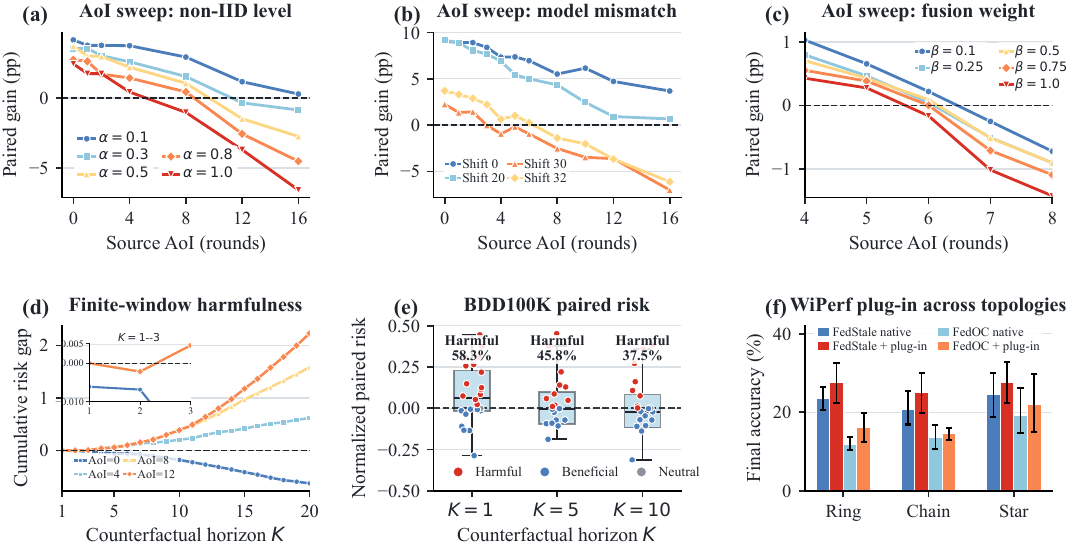}
\caption{Evidence chain from frozen outputs. (a)--(c) AoI interactions with
non-IID level, source--target mismatch, and fusion weight; dashed lines denote
zero paired gain. (d) Finite-window cumulative risk-gap curves for four AoI
levels; the dashed line denotes zero risk gap. (e)
BDD100K paired normalized-risk distributions at $K\in\{1,5,10\}$; point
colors identify harmful, beneficial, and neutral events. (f)
WiPerf accuracy before and after adding the diagnostic plug-in to two native
policies. Curves are seed means under panel-specific protocols; intervals are
omitted visually. Panel (e) contains the 24 events from the held-out BDD100K
test split.}
\label{fig:experiments}
\end{figure*}

\section{Experimental Evaluation}
\subsection{Experimental Setup}
Controlled paired sweeps use MNIST, 60 clients, and 100 rounds. Relay-on and
relay-off runs share initialization, client order, and subsequent randomness.
The non-IID sweep uses $\alpha\in\{0.1,0.3,0.5,0.8,1\}$ and seeds 41--45.
The fusion sweep uses $\beta\in\{0.1,0.25,0.5,0.75,1\}$ and the same five
seeds; panel (c) displays its completed $A\in\{4,5,6,7,8\}$ subset. The
archived dense mismatch sweep uses seeds 42, 103, and 202, assignment shifts
$\{0,10,20,24,28,30,32\}$, and a denser AoI grid; panel (b) displays shifts
$\{0,20,30,32\}$. No curve interpolates an unobserved setting. Five-ES
experiments compare Ring, Chain, and Star
using native relay baselines and a temporally ordered WiPerf vehicular Wi-Fi
trace~\cite{teixeira2022wiperf}. The replay preserves measurement order but
maps three measured radio streams to directed ES edges; it is neither a set of
independent vehicle traces nor a THz field trial.

\begin{table}[H]
\centering
\caption{Frozen evaluation protocols. A dash means not applicable.}
\label{tab:protocols}
\scriptsize
\setlength{\tabcolsep}{2.5pt}
\begin{tabular}{@{}llll@{}}
\toprule
Evidence & Task/trace & Seeds & Primary sweep \\
\midrule
Non-IID/AoI & MNIST & 5 & $\alpha,A$ \\
Mismatch/AoI & MNIST & 3 archived & shift,$A$ \\
Fusion/AoI & MNIST & 5 & $\beta,A$ \\
Complex task & BDD100K & 3/3/3 & $K=1,5,10$ \\
Cross-task check & CIFAR-10 & 3 & Ring, Star \\
Network/plugin & WiPerf & 5 & topology, policy \\
\bottomrule
\end{tabular}
\end{table}

The complex-task check uses BDD100K semantic segmentation~\cite{yu2020bdd100k}
with DeepLabV3--ResNet50~\cite{chen2018deeplab}, normalized paired rollouts
with $\gamma=0.95$, and nine seeds partitioned before evaluation: 61--63 for
calibration, 64--66 for validation, and 67--69 for the final test split.
Each split contains 24 paired events; panel (e) uses test events only. Baselines include
Never/Always Relay, Random, validation-fixed AoI, FedAsync, FedStaleWeight, and
FedOC. All curves are seed means; seed-level 95\% intervals are computed but
omitted from the plots for readability. A zero-crossing is treated as
directional only when its interval excludes zero. HRR is undefined under zero
acceptance, which is abstention rather than evidence of safety.
We also reuse a frozen three-seed CIFAR-10 scope check (five ESs, 50 rounds,
$\alpha=0.1$, $\beta=1$, Ring/Star), reported separately from BDD100K.

\subsection{Harmfulness Existence and Mechanisms}
Figure~\ref{fig:experiments}(a)--(c) supports the mechanism rather than an
exact threshold. At $\alpha=0.5$, paired gain falls from $+3.71$ percentage
points (pp) at AoI zero to $-2.74$ pp at AoI 16; its corresponding seed-level
95\% intervals are $[1.68,5.74]$ and $[-7.31,-2.19]$ pp. Changing non-IID
level or source assignment moves the curve and its crossing. The five-$\beta$
sweep likewise changes the magnitude around the crossing, but its ordering is
not monotone in $\beta$ on this finite grid. This agrees with
Eq.~(\ref{eq:orientation}): fusion strength scales both the signed alignment
and quadratic mismatch terms and therefore does not determine the sign alone.
The finite grids are not perfectly monotone,
which is consistent with Proposition~1: age expands the displacement region
but does not determine alignment sign.

Panel (d) directly tests the finite-window definition. We use the archived
strong-$\Delta w$ paired trajectories, average the six warmup/pretraining
settings within each seed, and then average the three seeds. The mean
cumulative risk gaps at $K=20$ are $-0.63$, $0.62$, $1.59$, $2.23$, and
$2.41$ for $A=0,4,8,12,16$, respectively. The plotted settings
$A=0,4,8,12$ show the non-crossing control and the onset of positive risk;
$A=16$ is retained in Table~\ref{tab:horizon}. For readability, the main
panel shows $K=1,\ldots,20$ and an inset enlarges $K=1,\ldots,3$ around the
zero crossing with vertical range $[-0.01,0.005]$. The early $A=4,8,12$
trajectories overlap numerically before separating at later horizons. This is
evidence for a finite observation window, not an exact universal $K^\star$.

The link-success sweep gives Always Relay HRR $45.1\%$, $37.9\%$, and
$22.4\%$ at probabilities $0.1$, $0.5$, and $0.99$ (non-monotone between
them), while zero acceptance at the largest latency is an outage boundary.
The mobility check similarly reduces delivery success from 0.645 to 0.210 and
final accuracy from 0.642 to 0.203 as speed rises from 30 to 150 km/h.

BDD100K confirms coexistence beyond digit classification. Panel (e) shows
event-level normalized paired-risk distributions at $K=1,5,10$. Harmful
events account for 58.3\%, 45.8\%, and 37.5\%, respectively, while both
positive and negative risk values remain present at every horizon. The
distribution view exposes event heterogeneity hidden by a single rate curve:
the same BDD100K task contains both harmful and beneficial relays, and the
observed sign depends on the counterfactual horizon. A 512-dimensional sketch
tracks full-model distance with Spearman correlation 0.976, supporting
low-overhead mismatch measurement. The CIFAR-10 check likewise contains
harmful relay events: Always Relay has HRR 52.1\% on Ring and 57.2\% on Star,
whereas the diagnostic has HRR 45.4\% on Ring and accepts no relay on Star.
Its final accuracy is 0.1338/0.1449 on Ring/Star, compared with 0.1449/0.1449
for Never Relay. These results confirm that harmfulness persists on a more
complex image task, while also exposing conservative plug-in behavior; they
are scope evidence rather than a cross-task performance claim. Fixed-AoI
sweeps likewise show topology-dependent best thresholds.

The three-seed MNIST horizon sweep ($K=1,\ldots,20$, $\gamma=1$) shows that
larger AoI makes harm more prevalent at $K=20$; on 63 archived cases,
fixed-window accuracy is 0.508, 0.556, and 0.429 for $K=1,10,20$.

\begin{table}[t]
\centering
\caption{Finite-window harmfulness at $K=20$ (three seeds).}
\label{tab:horizon}
\setlength{\tabcolsep}{4.0pt}
\begin{tabular}{lccccc}
\toprule
AoI $A$ & 0 & 4 & 8 & 12 & 16 \\
\midrule
Harmful configs & 5/18 & 16/18 & 18/18 & 18/18 & 18/18 \\
Mean risk gap & $-0.63$ & 0.62 & 1.59 & 2.23 & 2.41 \\
\bottomrule
\end{tabular}
\end{table}

A separate dense mismatch sweep checks the nominal boundary in
(\ref{eq:boundary}) using one frozen calibration,
$\widehat c_{\Delta}=0.0707946$. Across seven source-assignment shifts, five
have finite empirical thresholds; boundary-class accuracy is 85.7\%, the
finite-threshold MAE is 2.19 AoI rounds, and the worst error is 6.31. We do not
mix these values with the alternative calibration. The closed form therefore
captures boundary migration, not the exact counterfactual crossing.

\subsection{Heuristic Plug-in Case Study and Limits}
Panel (f) asks only whether harmfulness information is operationally useful.
On Ring, FedStaleWeight accuracy changes from 23.49\% to 27.66\% and FedOC
from 11.82\% to 16.19\%; on Chain the changes are 20.71\% to 24.99\% and
13.71\% to 13.56\%; on Star they are 24.50\% to 27.47\% and 19.20\% to
20.88\%. FedStaleWeight HRR changes from 26.55\% to 25.62\% on Chain, from
28.94\% to 29.75\% on Ring, and from 22.77\% to 23.05\% on Star. These mixed
outcomes demonstrate a usable interface but no topology-independent gain.

The held-out BDD100K gate is the stronger failure boundary: at $K=5$, risk
AUROC is 0.455, BFR is 100\%, and the conservative rule accepts no test event.
Zero acceptance has no collaboration value and is not a safety certificate.
The plug-in is therefore an exploratory post-delivery diagnostic, not a
scheduler, resource allocator, or cross-environment guarantee. Reproducibility
is maintained through frozen configuration, seed-level, per-round, and raw
paired-event outputs; offline counterfactual labels never enter online
decisions.

\section{Conclusion}
We identified a receiver-side failure mode in multi-ES vehicular learning: a
model may be delivered successfully yet harm the target learner. The finite-
horizon counterfactual metric separates this event from packet failure and
ordinary staleness, while the analysis and paired sweeps show that AoI,
mismatch, alignment, fusion strength, and link dynamics jointly shape its
occurrence. BDD100K and measured Wi-Fi trace replay extend the evidence beyond
a single toy setting. A receiver diagnostic improves selected native-policy
cases, but its Star and held-out BDD100K failures prevent a general performance
or safety claim. The contribution is therefore a closed harmfulness
definition, mechanism, and evaluation methodology, with the plug-in serving as
an operational case study. Future work should learn transferable uncertainty-
aware diagnostics from larger environment-level splits and integrate them with
native topology, bandwidth, and routing control.

\bibliographystyle{IEEEtran}
\bibliography{article_new}
\end{document}